\documentclass[runningheads]{llncs}
\usepackage[T1]{fontenc}
\usepackage{graphicx}
\usepackage{xurl}
\usepackage{hyperref}
\usepackage{makecell}
\usepackage{tabularray}
\usepackage{booktabs}
\usepackage{bbding}

\newcommand{\sectionrow}[1]{\addlinespace[1pt]\multicolumn{11}{l}{\footnotesize\itshape #1}\\\addlinespace[3pt]}
\begin{document}
\begin{sloppypar}
\title{A Lightweight Standalone VR Environment for Procedural Lunar Gateway Training: Design, Implementation and Preliminary Evaluation}
\titlerunning{A Lightweight VR Environment for Procedural Lunar Gateway Training}
%
\author{Azamat Maraimbekov\inst{1}\orcidID{0009-0008-3250-797X} \and
Maciej Grzeszczuk\inst{1,2}\orcidID{0000-0002-9840-3398} \Envelope \and
Kinga Skorupska\inst{1,3}\orcidID{0000-0002-9005-0348}}
%
\authorrunning{Azamat Maraimbekov et al.}
%
\institute{Polish-Japanese Academy of Information Technology, Warsaw, Poland \email{grzeszczuk@pjwstk.edu.pl} \and
The Institute of Psychology of the Polish Academy of Sciences, Warsaw, Poland\\ \and
NASK - National Research Institute, Warsaw, Poland}
%
\maketitle              
\begin{abstract}

Space exploration missions require astronauts to perform standardized operational procedures under demanding environmental conditions, and VR has therefore become an important component of astronaut training. Many existing solutions, however, rely on high-end hardware and instructor-intensive workflows. This paper presents a lightweight, modular proof-of-concept training environment designed specifically for standalone VR headsets. The system recreates selected Lunar Gateway operational scenarios, including zero-gravity locomotion, emergency response and EVA procedures, with contextual just-in-time instructional support. An initial user study (n=10) with participants without prior spaceflight experience examined user experience, task execution and immediate knowledge recall. Although the~study is exploratory and limited by its sample size, it demonstrates the feasibility of delivering a modular VR environment on resource-constrained standalone hardware and lays the groundwork for future adaptive training environments incorporating continuous human-performance assessment.

\keywords{Lunar Gateway \and LGSS \and microgravity \and human performance \and astronaut training \and virtual reality \and stress \and simulation environment.}
\end{abstract}
\section{Introduction and Related Works}

The Artemis Program \cite{NASA2020ArtemisPlan} is a NASA-led initiative aimed at returning humans to the Moon for the first time since the Apollo 17 mission in 1972 \cite{MissionEvaluationTeam1973Apollo17}, establishing a sustainable human presence on the lunar surface towards future crewed exploration of Mars. 

Crews in space must adapt to altered circadian rhythms, lighting conditions, confined living space and constant background noise. These factors must be taken into account at all stages of mission planning and execution, from candidate selection \cite{silburn2026selecting} and ground training \cite{walsberg2024minified} to skill maintenance during the mission itself.

Astronaut training includes simulated microgravity in parabolic flights \cite{saling2024testing}, neutral buoyancy pools \cite{seedhouse2024buoyancy}, mockup facilities \cite{NASA2025CrewOperationsTraining}, remote field survival scenarios and, increasingly, VR and~Mixed Reality environments \cite{bensch2023augmented}. Space-related immersive training examples include the use of standalone VR aboard the ISS \cite{ennis2021astronaut}, AR for future lunar human operations supported by a virtual testbed \cite{bensch2023augmented}, and testing of XR technologies during partial-gravity parabolic flights \cite{saling2024testing}. NASA's crew operations training also combines VR with other training methods and facilities, including mock-ups and integrated simulations \cite{NASA2025CrewOperationsTraining}. These examples provide context for our use of standalone VR, but also show that a VR application is only one part of a broader training process.

VR training is also well established outside the space sector, e.g.\ in firefighting~\cite{NorthdocksFirefighterVR}, diving \cite{divarathna2026scuba}, flight training \cite{gonzalo2026virtual} and~mining \cite{zujovic2026framework}. In immersive VR training contextual guidance and procedural instructions can be delivered precisely when they become relevant to the current activity. Just-in-time presentation reduces unnecessary cognitive load by avoiding temporal separation between instruction and execution, allowing procedural knowledge to be directly associated with the~experienced task and improving transfer of acquired skills \cite{Kester2001JIT}.

Modern simulation platforms enable continuous observation of trainee performance through multimodal behavioral and physiological measurements, including heart rate, eye movements, voice characteristics, or galvanic skin response. This information can be used to dynamically adapt the structure and parameters of the training scenario \cite{grzeszczuk2025building,gonzalo2026virtual}. 
Traditionally, such observation and adaptation have been carried out by human instructors, e.g.\ in full-flight simulators used for airline type-rating \cite{Caro1984FlightCrewTrainingReview}, air traffic controller training involving human pseudo-pilots \cite{Atceken2020PseudoPilot}, and crewed space mission simulations supervised by~multidisciplinary instructor teams \cite{NASA2025CrewOperationsTraining}. Automating observation, assessment and adaptation effectively decouples training quality from the continuous availability of expert instructors, making adaptive simulation feasible or more accessible in domains where the cost of instructor-led supervision has previously been prohibitive or~the~access to experts was scarce \cite{sohlin2025immersive}. 
Hence, lowering the entry barrier, both in terms of infrastructure costs and the characteristics of~the~test group by using a phased approach may positively impact the feasibility of projects \cite{grzeszczuk2025building}. 

\subsection{Contribution of this Work}
We present a lightweight, modular environment that runs on entry-level standalone VR headsets and introduces novices to the standard operating procedures and environment of~the~Lunar Gateway station.
The Lunar Gateway provides a particularly suitable case study because it combines constrained living space, standardized operational procedures, extensive EVA activities and communication delays, making it representative of future long-duration space missions. 
Unlike the ISS standalone-VR work \cite{ennis2021astronaut} and the AR virtual testbed for lunar human operations \cite{bensch2023augmented}, this work focuses on a modular Lunar Gateway environment combining simulated interior and exterior spaces, zero-gravity locomotion, stationary-object interaction and four short scenarios.
\\

We address three research questions: \begin{enumerate}
    \item Whether a dedicated VR environment, even when running on limited-performance devices, can support procedural familiarization.
    \item Whether users with no prior knowledge of space operations are able to understand and perform the simplified tasks after interacting with the~simulation.
    \item Whether early-stage evaluation involving non-expert users provides actionable feedback for iterative refinement of procedural VR environments.
\end{enumerate}

\section{Methods}

\subsection{Lunar Gateway Functional Analysis}
\label{lgss-model}

Due to the scarcity of precise architectural data for the Lunar Gateway \cite{NASAGatewayStation}, we reviewed available scientific publications to~approximate the station's layout and unique environmental constraints, creating a~virtual replica for user testing. We analyzed information about each module (Airlock, Lunar I-HAB, Habitation and Logistics Outpost, Power and Propulsion Element, Canadarm3 and Orion) and synthesized information of their possible roles, logic and design. 

\subsection{Simulation Design}

\noindent
\textbf{Orbit Modeling.}
The Gateway's near-rectilinear halo orbit (NRHO) has a period of about 6.5 days \cite{mccarthy2024strategies}. The simulation starts approximately 1--2 days before perilune over the Moon's North Pole, leaving time for preparatory tasks that must be completed before the station's closest approach.
The~simulation also reflects the fact that the Moon, Earth and Sun are all visible during EVA. Although not technically essential, this view may affect astronauts' perception of safety and reliance on the spacecraft, which is an important factor in a psychological well-being \cite{yaden2016overview}.

\noindent
\textbf{Zero-Gravity Movement.}
Locomotion simulates zero gravity. Activating the thruster gradually accelerates the user in the direction of movement, and the user can turn freely in any direction, producing a floating motion with no gravity pinning the body to a floor. Users can also grab handrails to stop drifting or to stabilize themselves before moving on.

\noindent
\textbf{Interactions.} The interactions allow users to practice emergency handling and station maintenance. Supported interactions include grabbing and throwing items, UI controls and interaction with stationary items, such as levers, wheels and buttons. The interactive displays also serve as contextual training aids, providing just-in-time instructions and task-specific knowledge precisely when required by the current stage of the procedure. 

\subsection{Tasks Design}
\label{tasks}

\begin{figure}
        \centering
         \includegraphics[width=1\linewidth]{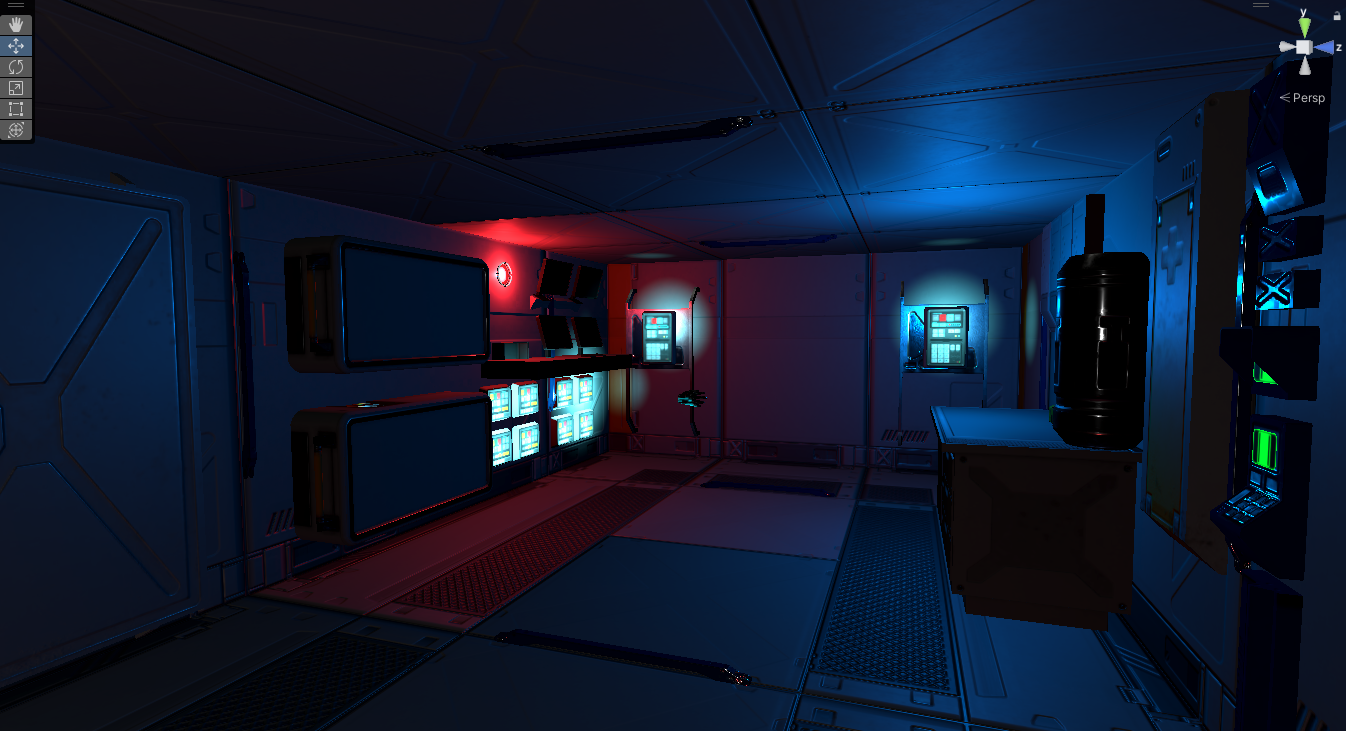}
        \caption{Interior during the power outage scenario. The absence of primary lighting forces participants to navigate using emergency illumination and contextual cues.}
        \label{fig:interiorNOLIGHT}
\end{figure}

\noindent
\textbf{Power Outage} is the first task that the user has to handle once they are in the interior (see Figure \ref{fig:interiorNOLIGHT}). There is no primary lighting enabled, the supporting information UI is not active, and the station is alerting the user of an unknown issue. To complete this task, the user has to put an orange container key into the~target socket. 

\noindent
\textbf{Decompression event}
is activated once the power outage task is completed. The adjacent Airlock module has been decompressed, and the user is required to restore a safe air pressure level by turning two pipe wheels at least $90^\circ$ clockwise before proceeding to it. An information menu opens a knowledge-base page describing the particular part of the infrastructure, its functionality and importance, and the procedures to follow.

\noindent
\textbf{EVA} is the first exterior task (see Figure~\ref{fig:eva}). The~user starts outside the station, next to the Airlock module. A helmet oxygen indicator starts at 100\% and slowly decreases. The user has to find a red antenna with a lever. Pulling the lever deactivates the antenna, turns it towards Earth and triggers the final scenario.

\noindent
\textbf{Oxygen leak} event simulates that the spacesuit has been damaged and is losing oxygen. The user has to swiftly return to the Airlock module. The~helmet O$_2$ level indicator glows red and drops at a rapid rate.\footnote{The normal oxygen drop rate is 1\% per 10 seconds, whereas the oxygen leak rate forces the drop to be equal to 1\% per 1.2 seconds.} On reaching the Airlock entrance, the user has to press a push button in order to complete the task.

The four scenarios were based on general ISS procedures and operational constraints. The full procedures are substantially more complex. Our scenarios retain only the broad context and action sequence. They serve as a proof of concept for the simulation.

\subsection{VR Simulation Environment}

Based on the analysis and assumptions synthesized in the Section \ref{lgss-model}, we've created a complete VR Simulation Environment. We used Unity Engine, Meta Quest Developer Hub and XR Interaction Toolkit to build components, interaction models and functionalities for navigating and testing objects of our VR environment. ProBuilder was used for designing, prototyping and building details interior and exterior model of the LGSS\footnote{An official NASA 3D-model was used as a basis of creating an exterior view of the Lunar Gateway.} and Unity Asset Store as a main source for necessary 3D models, textures, and other space-related assets\footnote{Resources used: Sci-Fi Level Construction Kit 2 by Velkin Labs (2019) for interior; Space Polygons: Modular Space Station by PULSAR BYTES (2023) for exterior; Earth and Planets Skyboxes by Stagit East (2019) for Earth, Moon and planets and Sci-Fi and Cyberpunk Music Pack by SLD Audio (2023) for background music.}. Sound samples were sourced from Freesound\footnote{Resources used: Interior Station Ambience by DaveOfDefeat2248 (2015); Helmet breathing by Kodack (2014); Spacesuit oxygen leak by Pastabra (2016); Interior Alarm by nackhe (2013) and Oxygen Leak Alarm by newlocknew (2020).}.

\begin{figure}
   \centering
   \includegraphics[width=1\linewidth]{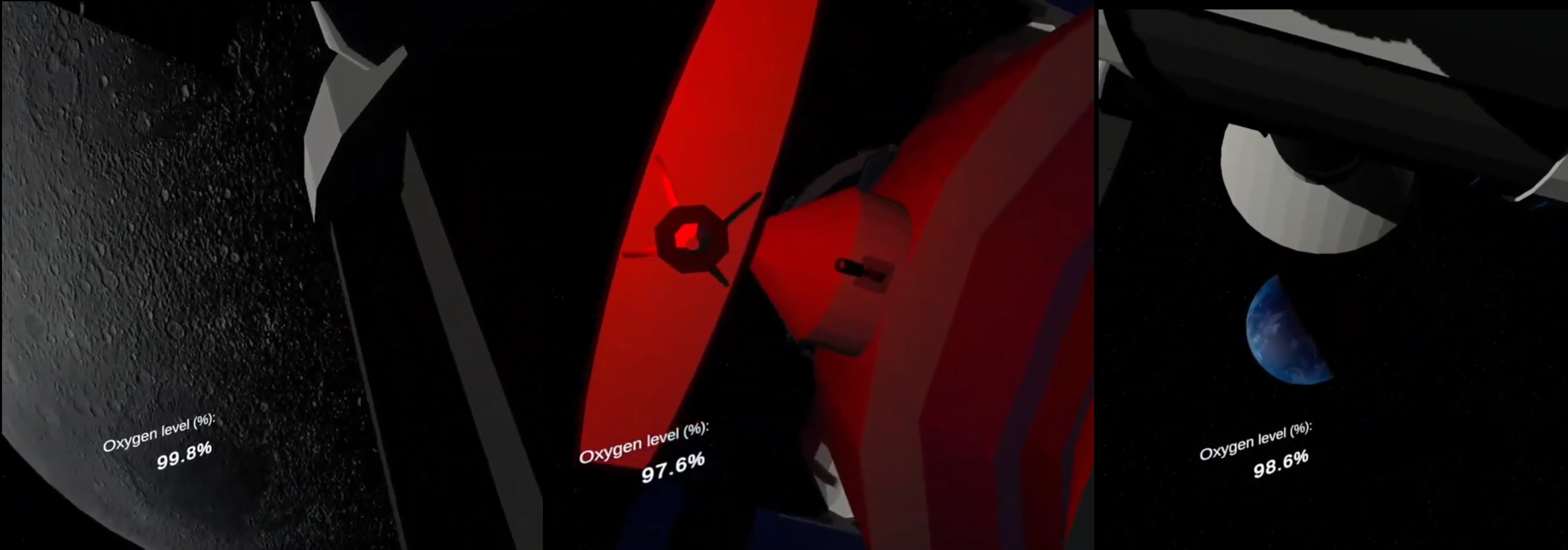}
   \caption{Single-eye VR screenshots from the EVA task, showing the station against the lunar surface (left), the red antenna and lever to be deactivated (center), and the view of Earth from the station with the oxygen level indicator visible in each panel (right).}
   \label{fig:eva}
\end{figure}

\begin{figure}[h!]
    \centering
    \includegraphics[width=1\linewidth]{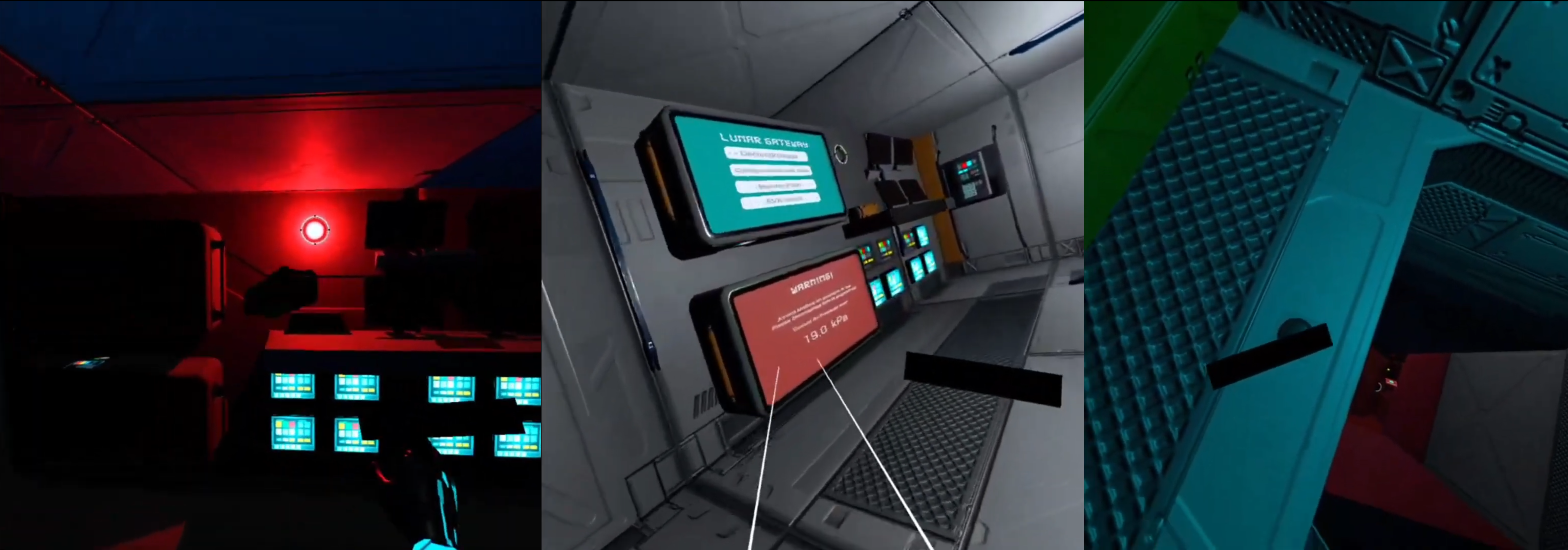}
    \caption{Screenshots from the interior tasks: the Power Outage stage requiring the user to locate the target socket (left), the Decompression event after pipe wheels had been turned (center), and the  Airlock module interior (right).}
    \label{fig:interior}
\end{figure}

The environment provides both simulated exterior (see Figure~\ref{fig:eva})  and interior (see Figure~\ref{fig:interior}) of the Lunar Gateway, with continuous zero gravity locomotion mechanics, all-direction turns and climbing / hand-rail assisted movement. The design and functionality of the simulated modules and interaction logic allowed implementation of four diverse testing scenarios, as defined in Section \ref{tasks}. The system had been designed and implemented as modular, allowing easy extensibility in the environment and the mechanics areas as well as the new operating procedures and training scenarios. 

\subsection{Test Procedure}

\textbf{Pre-survey} was designed to assess personality, proneness to get immersed into the application and baseline perceived stress of participants. It was presented as a Google Forms to be filled out prior to entering the simulation. It included demographic part with age, sex, nationality and experience with VR on a scale from 1 (``Never tried VR before'') to 7 (``Use/Play VR very often''). Ten-Item Personality Inventory (TIPI) \cite{Gosling2003BriefMeasure} was used to determine Extraversion, Agreeableness, Conscientiousness, Emotional Stability, and Openness to Experience. TIPI was included as an exploratory measure of individual differences, motivated by the relevance of psychological characteristics in astronaut selection. We also included the Immersive Tendencies Questionnaire  \cite{Rahman2020EyeGazeVisualization} and Perceived Stress Scale (PSS-10) \cite{Cohen1983PSS,Cohen1988PSS10} to describe participants' initial immersive tendencies and baseline stress. None of these measures was a primary outcome of the study.

\noindent
\textbf{Pre-flight briefing} familiarized participants with the Oculus Quest 3 headset and instructed them on how to position their body, use the buttons and move inside the simulation. 
\noindent
\textbf{Simulation phase} was the core part of the experiment. After short familiarization with the controls and movement, each participant was supposed to perform four tasks (presented in the same sequence) -- see Section \ref{tasks}. Execution time for multiple attempts was summed up, with number of iterations noted.
\noindent
In \textbf{post-survey} we asked five questions measuring immersion \cite{Fitzgerald2020EEQ}, asked participants to rate their perceived stress during the tasks on a 1--5 scale, and gathered open responses regarding the experience. The phase ended with a short knowledge quiz of four open questions (decompression, EVA, purpose of the Airlock, importance of stable communication) assessing immediate recall. Answers were evaluated against the material presented in the simulation; partial or simplified answers were counted as correct, and missing, incorrect or off-topic answers as incorrect.

\section{Results}

\subsection{Preliminary User Tests}

\noindent
\textbf{Participants.}
User tests were conducted in June 2025 with a total of 10 volunteers recruited in-house (see Table \ref{tab:pre-survey} for characteristics gathered in pre-survey). This was an initial, formative test intended to test the application, observe how non-expert users approached the four tasks and collect feedback on usability and task execution. The sample was not intended to represent astronauts or provide statistical evidence of training effectiveness. The participants did not have any prior knowledge or interests regarding space and the associated procedures. The sample size reflected the practical scope of this initial in-house evaluation rather than a statistical power calculation.

\begin{table}[ht]
\centering
\caption{Pre-study measures gathered for each participant: demographics data and VR experience, TIPI personality scores, Immersive Tendencies, and Perceived Stress Scale (reported before the tasks). Nationality codes represent: PL - Poland, UA - Ukraine, DK - Denmark, EG - Egypt, RU - Russia. ``Mod'' in Stress Level represents ``Moderate''.}
\label{tab:pre-survey}
\setlength{\tabcolsep}{4pt}
\scriptsize
\begin{tabular}{lcccccccccc}
\toprule
\addlinespace[6pt]
{\footnotesize\bfseries Participant} & {\footnotesize\bfseries P1} & {\footnotesize\bfseries P2} & {\footnotesize\bfseries P3} & {\footnotesize\bfseries P4} & {\footnotesize\bfseries P5} & {\footnotesize\bfseries P6} & {\footnotesize\bfseries P7} & {\footnotesize\bfseries P8} & {\footnotesize\bfseries P9} & {\footnotesize\bfseries P10} \\
\addlinespace[2pt]
\midrule
\sectionrow{Demographics and VR experience of the participants}
Gender             & F  & M  & M  & M  & M  & M  & M  & M  & F  & F  \\
Nationality        & PL & UA & PL & PL & DK & PL & DK & EG & RU & UA \\
\addlinespace[2pt]
Experience with VR & 1  & 4  & 1  & 4  & 2  & 1  & 2  & 2  & 1  & 3  \\
\midrule
\sectionrow{TIPI personality scores}
Extraversion        & 5.0 & 5.0 & 4.0 & 4.5 & 4.5 & 2.0 & 2.5 & 5.5 & 5.0 & 6.5 \\
Agreeableness       & 4.5 & 3.0 & 3.5 & 2.5 & 3.5 & 4.0 & 5.0 & 5.5 & 4.5 & 6.5 \\
Conscientiousness   & 4.0 & 7.0 & 6.5 & 5.0 & 5.5 & 5.0 & 6.5 & 3.0 & 6.5 & 4.5 \\
Emotional Stability & 5.0 & 5.0 & 6.0 & 5.0 & 6.0 & 5.0 & 6.0 & 3.0 & 5.0 & 4.0 \\
Openness            & 5.5 & 6.5 & 3.5 & 4.5 & 4.0 & 5.0 & 5.5 & 5.5 & 6.0 & 6.5 \\
\midrule
\sectionrow{Immersive Tendencies}
Alertness   & 2 & 5 & 3 & 4 & 6 & 5 & 4 & 3 & 6 & 5 \\
Involvement & 1 & 7 & 6 & 3 & 2 & 7 & 6 & 3 & 7 & 3 \\
Engulfing   & 3 & 7 & 2 & 4 & 5 & 6 & 6 & 3 & 4 & 6 \\
Frequency   & 3 & 6 & 2 & 3 & 5 & 2 & 1 & 2 & 3 & 1 \\
\midrule
\sectionrow{Perceived Stress Scale reported before tasks}
Score    & 13  & 15  & 21  & 19  & 6   & 12  & 16  & 24  & 8   & 19  \\
\addlinespace[1pt]
Stress Level & Low & Mod & Mod & Mod & Low & Low & Mod & Mod & Low & Mod \\
\bottomrule
\end{tabular}
\end{table}


\begin{table}[h]
\centering
\caption{Knowledge Check Results and Stress Assessment during the tasks.}
\label{tab:additional}
\setlength{\tabcolsep}{4pt}
\scriptsize
\begin{tabular}{lcccccccccc}
\toprule
{\footnotesize\bfseries Participant} & {\footnotesize\bfseries P1} & {\footnotesize\bfseries P2} & {\footnotesize\bfseries P3} & {\footnotesize\bfseries P4} & {\footnotesize\bfseries P5} & {\footnotesize\bfseries P6} & {\footnotesize\bfseries P7} & {\footnotesize\bfseries P8} & {\footnotesize\bfseries P9} & {\footnotesize\bfseries P10} \\
\addlinespace[2pt]
\midrule
{\footnotesize Stress scale} & {\footnotesize 3} & {\footnotesize 4} & {\footnotesize 4} & {\footnotesize 1} & {\footnotesize 4} & {\footnotesize 4} & {\footnotesize 4} & {\footnotesize 5} & {\footnotesize 2} & {\footnotesize 3} \\
{\footnotesize Correct Answers} & {\footnotesize 4} & {\footnotesize 2} & {\footnotesize 4} & {\footnotesize 2} & {\footnotesize 2} & {\footnotesize 2} & {\footnotesize 1} & {\footnotesize 1} & {\footnotesize 3} & {\footnotesize 3} \\
\midrule
\sectionrow{Breakdown of correct answers by item}
Decompression & YES & YES & YES & YES & YES & YES & NO  & NO  & YES & YES \\
EVA           & YES & NO  & YES & NO  & NO  & NO  & NO  & NO  & NO  & YES \\
Airlock       & YES & NO  & YES & YES & YES & YES & NO  & NO  & YES & NO  \\
Communication & YES & YES & YES & NO  & NO  & NO  & YES & YES & YES & YES \\
\bottomrule
\end{tabular}
\end{table}

\noindent
\textbf{Reception.} All the test participants gave subjective feedback afterward. 100\%~of responses showed participants' positive opinion for both exterior and interior simulation. The reported issues were: difficult zero gravity movement, no button for instant repositioning to a default position (upset recovery), small space in the interior side. The exterior side, on the other hand, received no issues, with participants showing their excitement about that part particularly.

\noindent
\textbf{Performance.} Both P1 and P3 scored the highest, having~4/4 questions answered correctly (see Table \ref{tab:additional}). The lowest scores, however, were of P7 and P8, both with 1/4 correct answers.

\noindent
\textbf{Average and Total Performance Time.} 
We calculated both average and total performance times based on the timer results (see Table~\ref{tab:times}). Total time ranged from 7:38 to 26:55 (min:s), and average time per scenario ranged from 1:54 to 6:44. The decompression task (Interior 2) took the longest for most participants, while the oxygen leak event (Exterior 2) was the shortest for all participants. The results show considerable individual variability.

\begin{table}[h]
\centering
\caption{Performance times per participant: total time, average time per scenario, and the breakdown by individual scenario. All values in min:s.}
\label{tab:times}
\setlength{\tabcolsep}{4pt}
\scriptsize
\begin{tabular}{lcccccccccc}
\toprule
{\footnotesize\bfseries Participant} & {\footnotesize\bfseries P1} & {\footnotesize\bfseries P2} & {\footnotesize\bfseries P3} & {\footnotesize\bfseries P4} & {\footnotesize\bfseries P5} & {\footnotesize\bfseries P6} & {\footnotesize\bfseries P7} & {\footnotesize\bfseries P8} & {\footnotesize\bfseries P9} & {\footnotesize\bfseries P10} \\
\addlinespace[2pt]
\midrule
{\footnotesize Total Time} & {\footnotesize 26:55} & {\footnotesize 8:38} & {\footnotesize 22:46} & {\footnotesize 15:16} & {\footnotesize 14:41} & {\footnotesize 23:54} & {\footnotesize 22:17} & {\footnotesize 17:26} & {\footnotesize 11:35} & {\footnotesize 7:38} \\
{\footnotesize Average Time} & {\footnotesize 6:44} & {\footnotesize 2:10} & {\footnotesize 5:42} & {\footnotesize 3:49} & {\footnotesize 3:40} & {\footnotesize 5:58} & {\footnotesize 5:34} & {\footnotesize 4:22} & {\footnotesize 2:54} & {\footnotesize 1:54} \\
\midrule
\sectionrow{Breakdown by scenario}
Interior 1 & 5:00  & 1:56 & 2:06  & 2:00 & 2:12 & 4:30  & 2:25  & 4:45 & 2:04 & 2:32 \\
Interior 2 & 14:21 & 3:18 & 12:19 & 7:57 & 8:00 & 4:07  & 12:36 & 7:36 & 6:51 & 2:21 \\
Exterior 1 & 7:14  & 2:44 & 7:59  & 3:41 & 4:13 & 14:46 & 6:54  & 4:28 & 2:22 & 2:00 \\
Exterior 2 & 0:20  & 0:40 & 0:22  & 1:38 & 0:16 & 0:31  & 0:22  & 0:37 & 0:18 & 0:45 \\
\bottomrule
\end{tabular}
\end{table}

\noindent
TIPI scores and immersive tendencies were collected as exploratory measures. Given the small sample and the exploratory nature of the study, no meaningful conclusions can be drawn about relationships between personality, immersion and task performance or knowledge scores.

\section{Discussion}

Using affordable, consumer-grade hardware as a self-supporting platform for the VR solution reduces the barriers to conduct tests on larger groups of subjects. Early evaluation involving non-expert users enables rapid iterative refinement before engaging domain specialists, reducing the risk that usability issues dominate feedback obtained from highly specialized participants. Visual inspection of the exploratory data revealed several potentially interesting patterns involving personality and immersive tendencies; given the small sample size, these observations should be interpreted only as hypotheses motivating future research.

While our use of low-performance equipment was primarily intended to lower the accessibility barrier during development, obtaining confirmed, positive training results in lower-fidelity environments in the future could be useful in determining a reasonable compromise between equipment capabilities and the costs of operating it in space \cite{ennis2021astronaut}. The emergence of VR equipment in this environment also has additional benefits: without the need to transport additional weight, the same headset can be used for additional purposes, such as promoting crew well-being by engaging with art or nature during long stays in conditions of isolation and sensory deprivation \cite{pochwatko2023isolation}.

\subsection{Limitations}
This study is exploratory, with a limited sample (n=10) and no control group, so it cannot show whether VR is more effective than other training formats. The knowledge quiz was administered only after the session, without a pre-test or delayed follow-up, so it cannot establish learning gain or retention. The scenarios were intentionally simplified and have not been reviewed by spaceflight experts. Future studies should include a comparison condition and knowledge tests at specific time points after training.

\subsection{Future Work}

The current version of the environment should be viewed as the first step towards a broader adaptive VR training platform. In the short term, future work will focus on refining locomotion mechanics, introducing dedicated onboarding for novice users and reviewing the scenarios against authoritative procedures with domain experts.

A second direction of future work involves extending the platform with continuous psychophysiological monitoring. While the present study relied solely on self-reported baseline stress measurements, integrating physiological signals collected during task execution would enable objective estimation of cognitive workload and stress. This, in turn, would facilitate investigation of relationships between user state and task performance. Ultimately, larger-scale studies involving more diverse participant groups, domain experts and longitudinal knowledge assessment will provide the foundation for adaptive procedural training. 

\section{Conclusions}

We presented a lightweight, modular environment that runs on entry-level standalone VR headsets and introduces novices to the standard operating procedures and environment of~the~Lunar Gateway station. We evaluated it as a proof-of-concept in an exploratory study with participants (n=10) with no prior interest in spaceflight. 
The study demonstrates that a modular VR environment can be deployed on commercially available standalone hardware and used for exploratory user evaluation. It does not establish the validity of the simplified scenarios or the effectiveness of VR for astronaut training.

\begin{credits}

\end{credits}

\bibliographystyle{splncs04}
\bibliography{bibliography}

@inproceedings{mccarthy2024strategies,
  title={{Strategies and Applications for Sustained Multi-Vehicle Loitering in the Gateway NRHO}},
  author={McCarthy, Brian and Scheuerle, Stephen and Zimovan-Spreen, Emily and Davis, Diane},
  booktitle={AAS/AIAA Space Flight Mechanics Meeting},
  year={2024},
  note={AAS 24-240}
}

@article{yaden2016overview,
  title={{The overview effect: Awe and self-transcendent experience in space flight}},
  author={Yaden, David B and Iwry, Jonathan and Slack, Kelley J and Eichstaedt, Johannes C and Zhao, Yukun and Vaillant, George E and Newberg, Andrew B},
  journal={Psychology of Consciousness: Theory, Research, and Practice},
  volume={3},
  number={1},
  pages={1--11},
  year={2016},
  publisher={Educational Publishing Foundation},
  doi={10.1037/cns0000086}
}

@inproceedings{bensch2023augmented,
author = {Bensch, Leonie and Nilsson, Tommy and Demedeiros, Paul and Rometsch, Flavie},
year = {2023},
month = {04},
pages = {1-8},
title = {{Augmented Reality in Service of Human Operations on the Moon: Insights from a Virtual Testbed}},
doi = {10.1145/3544549.3585860}
}

@unknown{seedhouse2024buoyancy,
author = {Seedhouse, Erik},
year = {2024},
month = {03},
pages = {},
title = {{The development of a neutral buoyancy and virtual reality training system for training suborbital scientists}},
doi = {10.21203/rs.3.rs-4014297/v1}
}

@inproceedings{ennis2021astronaut,
author = {Ennis, Stephen and Rometsch, Flavie and Saling, Florian and Fischer, Beate and Mittler, Petra and Ferra, Lionel and Vizzi, Carlo and Casini, Andrea and Marnat, Maurice and Thevenot, Cecile and Boyer, Laure},
year = {2021},
month = {10},
pages = {},
title = {{Astronaut training on-board the International Space Station using a standalone Virtual Reality headset}}
}

@unknown{saling2024testing,
author = {Saling, Florian and Casini, Andrea and Treuer, Andreas and Costantini, Martial and Bensch, Leonie and Nilsson, Tommy and Ferra, Lionel},
year = {2024},
month = {10},
pages = {},
title = {{Testing and validation of innovative eXtended Reality technologies for astronaut training in a partial-gravity parabolic flight campaign}},
doi = {10.48550/arXiv.2410.14922}}

@inproceedings{divarathna2026scuba,
author = {Divarathna, Anuththara and K.G.M, Dinujaya and E.G.S.S, Gunasinghe and A.V.P, Buddima and Thanaweera Arachchi, Didula and Gamage, Aruna and Rubasinghe, Tharushi and Dabare, Charith},
year = {2026},
month = {01},
pages = {},
title = {{Virtual Reality Scuba Diving Simulator Supplementing Real-World Training While Addressing HCI Challenges}},
doi = {10.1109/ICAC69156.2025.11361522}
}

@article{zujovic2026framework,
author = {Zujovic, Lazar and Cvjetic, Aleksandar and Kecojevic, Vladislav and Gomilanović, Miljan and Stanic, Nikola and Bugarin, Dejan and Stankovic, Tanja},
year = {2026},
month = {07},
pages = {335-342},
title = {{A conceptual framework for improving employee training in surface mines through virtual reality and serious game}},
volume = {126},
journal = {Journal of the Southern African Institute of Mining and Metallurgy},
doi = {10.17159/2411-9717/3621/2026}
}

@article{sohlin2025immersive,
author = {Sohlin, Amalie and Kjærgaard, Jesper and Hoffmann, Ida Madeline and Chang, Todd and Poulsen, Anja and Lee, Joy and Gjærde, Line and Lund, Stine and Paulsen, Lone and Sorensen, Jette and Overbeck, Gritt},
year = {2025},
month = {06},
pages = {1222-1234},
title = {{Immersive virtual reality training: Addressing challenges and unlocking potentials}},
volume = {59},
journal = {Medical Education},
doi = {10.1111/medu.15748}
}

@article{gonzalo2026virtual,
author = {Gonzalo, Jonah},
year = {2026},
month = {05},
pages = {151-159},
title = {{Virtual Reality and Augmented Reality in Aviation Education and Pilot Training: A Systematic Review}},
volume = {Volume 02},
journal = {Global Journal of Engineering and Technology Research},
doi = {10.65150/EP-gjetr/V2E5/2026-04}
}

@inproceedings{walsberg2024minified,
author = {Waisberg, Ethan and Ong, Joshua and Zaman, Nasif and Kamran, Sharif Amit and Tavakkoli, Alireza and Lee, A},
year = {2024},
month = {03},
pages = {},
title = {{Minified Augmented Reality as an Astronaut Training Tool for Interplanetary Spaceflight}}
}

@techreport{NASA2020ArtemisPlan,
  author       = {{National Aeronautics and Space Administration}},
  title        = {{The Artemis Plan: NASA's Lunar Exploration Program Overview}},
  institution  = {National Aeronautics and Space Administration},
  month        = sep,
  year         = {2020},
  url          = {https://www.nasa.gov/wp-content/uploads/2020/12/artemis_plan-20200921.pdf}
}

@techreport{MissionEvaluationTeam1973Apollo17,
  author       = {{Mission Evaluation Team}},
  title        = {{Apollo 17 Mission Report}},
  institution  = {National Aeronautics and Space Administration},
  number       = {NASA-TM-X-69292},
  type         = {Technical Memorandum},
  year         = {1973},
  month        = mar,
  reportnumber = {JSC-07904},
  url          = {https://ntrs.nasa.gov/api/citations/19730015117/downloads/19730015117.pdf}
}

@inproceedings{grzeszczuk2025building,
  title={{Building Trustworthy Cognitive Monitoring for Safety-Critical Human Tasks: A Phased Methodological Approach}},
  author={Grzeszczuk, Maciej and Pochwatko, Grzegorz and Karpowicz, Barbara and Knapi{\'n}ski, Stanis{\l}aw and Kope{\'c}, Wies{\l}aw},
  booktitle={{Advancing Human-Computer Interaction for Space Exploration (SpaceCHI 2025)}},
  pages={11--1},
  year={2025},
  organization={Schloss Dagstuhl--Leibniz-Zentrum f{\"u}r Informatik}
}

@article{silburn2026selecting,
author = {Silburn, Alan},
year = {2026},
month = {01},
pages = {1-8},
title = {{Selecting Astronauts for Long-Duration Space Missions: Medical, Psychological, and Skill-Based Criteria for Success}},
volume = {19},
journal = {Journal of Science and Technology},
doi = {10.22034/jsst.2025.1590}
}

@online{NASAGatewayStation,
  author  = {{National Aeronautics and Space Administration}},
  title   = {Gateway},
  year    = {2023},
  url     = {https://www.nasa.gov/mission/gateway/}
}

@online{NASA2025CrewOperationsTraining,
  author  = {{National Aeronautics and Space Administration}},
  title   = {Crew \& Operations Training},
  year    = {2025},
  url     = {https://www.nasa.gov/reference/jsc-crew-operations-training/}
}

@online{NorthdocksFirefighterVR,
  author  = {{Northdocks GmbH}},
  title   = {Firefighter VR Mobile},
  url      = {https://firefightervrmobile.de/en/},
  urldate  = {2026-07-15}
}

@article{Gosling2003BriefMeasure,
  author  = {Samuel D. Gosling and Peter J. Rentfrow and William B. Swann Jr.},
  title   = {A Very Brief Measure of the Big-Five Personality Domains},
  journal = {Journal of Research in Personality},
  volume  = {37},
  number  = {6},
  pages   = {504--528},
  year    = {2003},
  doi     = {10.1016/S0092-6566(03)00046-1}
}

@inproceedings{Rahman2020EyeGazeVisualization,
  author    = {Yitoshee Rahman and Sarker Monojit Asish and Nicholas P. Fisher and Ethan C. Bruce and Arun K. Kulshreshth and Christoph W. Borst},
  title     = {Exploring Eye Gaze Visualization Techniques for Identifying Distracted Students in Educational VR},
  booktitle = {2020 IEEE Conference on Virtual Reality and 3D User Interfaces (VR)},
  year      = {2020},
  pages     = {868--877},
  publisher = {IEEE},
  doi       = {10.1109/VR46266.2020.00009}
}

@article{Cohen1983PSS,
  author  = {Sheldon Cohen and Tom Kamarck and Robin Mermelstein},
  title   = {A Global Measure of Perceived Stress},
  journal = {Journal of Health and Social Behavior},
  year    = {1983},
  volume  = {24},
  number  = {4},
  pages   = {385--396},
  doi     = {10.2307/2136404}
}

@incollection{Cohen1988PSS10,
  author    = {Sheldon Cohen and Gail M. Williamson},
  title     = {Perceived Stress in a Probability Sample of the United States},
  booktitle = {The Social Psychology of Health: Claremont Symposium on Applied Social Psychology},
  editor    = {Shirley Spacapan and Stuart Oskamp},
  publisher = {Sage Publications},
  address   = {Newbury Park, CA},
  year      = {1988},
  pages      = {31--67},
  isbn       = {9780803930820}
}

@inproceedings{Fitzgerald2020EEQ,
  author    = {Alexander Fitzgerald and Sam Huang and Kyle Sposato and Dongjie Wang and Mark Claypool and Emmanuel Agu},
  title     = {The Exergame Enjoyment Questionnaire (EEQ): An Instrument for Measuring Exergame Enjoyment},
  booktitle = {Proceedings of the 53rd Hawaii International Conference on System Sciences},
  year      = {2020},
  pages     = {3397--3406},
  doi       = {10.24251/HICSS.2020.416},
  url       = {http://hdl.handle.net/10125/64158}
}

@article{Kester2001JIT,
  author  = {Liesbeth Kester and Paul A. Kirschner and Jeroen J. G. van Merriënboer and Anita Baumer},
  title   = {Just-in-Time Information Presentation and the Acquisition of Complex Cognitive Skills},
  journal = {Computers in Human Behavior},
  year    = {2001},
  volume  = {17},
  number  = {4},
  pages   = {373--391},
  doi     = {10.1016/S0747-5632(01)00011-5}
}

@INPROCEEDINGS{pochwatko2023isolation,
  author={Pochwatko, Grzegorz and Kopec, Wieslaw and Swidrak, Justyna and Jaskulska, Anna and Skorupska, Kinga H. and Karpowicz, Barbara and Masłyk, Rafał and Grzeszczuk, Maciej and Barnes, Steven and Borkiewicz, Paulina and Kobyliński, Paweł and Pabiś-Orzeszyna, Michał and Balas, Robert and Lazarek, Jagoda and Dufresne, Florian and Bensch, Leonie and Nilsson, Tommy},
  booktitle={2023 IEEE International Symposium on Mixed and Augmented Reality (ISMAR)}, 
  title={Well-being in Isolation: Exploring Artistic Immersive Virtual Environments in a Simulated Lunar Habitat to Alleviate Asthenia Symptoms}, 
  year={2023},
  volume={},
  number={},
  pages={185-194},
  doi={10.1109/ISMAR59233.2023.00033}}

@inproceedings{Caro1984FlightCrewTrainingReview,
  author    = {Paul W. Caro},
  title     = {Flight Crew Training Technology: A Review},
  booktitle = {Flight Training Technology for Regional/Commuter Airline Operations: Regional Airline Association/NASA Workshop Proceedings},
  year      = {1984},
  editor    = {A. T. Lee and J. K. Lauber},
  publisher = {NASA},
  series    = {NASA Conference Publication},
  volume    = {2348},
  pages     = {1--14},
  url       = {https://ntrs.nasa.gov/citations/19850009701}
}

@article{Atceken2020PseudoPilot,
  author  = {Eren Atceken and others},
  title   = {Handling the Pseudo Pilot Assignment Problem in Air Traffic Control Training by Using NASA TLX},
  journal = {Journal of Air Transport Management},
  year    = {2020},
  volume  = {89},
  pages   = {101934},
  doi     = {10.1016/j.jairtraman.2020.101934}
}
\end{sloppypar}
\end{document}